\pdfoutput=1
\documentclass[sigconf,nonacm]{acmart}
\usepackage{graphicx}
\usepackage{amsmath}
\usepackage{array}
\usepackage{subcaption}
\usepackage{xspace}
\newcommand{\sysname}{Homin\xspace}
\usepackage{siunitx}
\NewDocumentCommand{\old}{+m}{{\leavevmode#1}}
\newcommand\editharsh[1]{#1}
\makeatletter
\newcommand\boldparagraph{\def\@toclevel{4}%
  \@startsection{paragraph}{4}{\z@}%
  {-.5\baselineskip \@plus -2\p@ \@minus -.2\p@}%
  {-3.5\p@}%
  {\ACM@NRadjust{\normalfont\bfseries\@adddotafter}}}
\makeatother

\newcommand{\squishlist}{
	\begin{list}{$\bullet$}
		{  \setlength{\leftmargin}{+0.15in}
		} }
\newcommand{\squishend}{
	\end{list} }
\newcommand{\new}{\vskip 0.75em plus 0.15em minus .1em}

\begin{document}

\title{Homin: Indoor Sound Source Localization by Learning What the Floor Plan Leaves Out}

\author{Danyil Butkovskyi}
\email{dbutkovs@umd.edu}
\affiliation{%
  \institution{University of Maryland}
  \department{Department of Computer Science}
  \city{College Park}
  \state{Maryland}
  \country{USA}}

\author{Harshvardhan Takawale}
\email{htakawal@umd.edu}
\affiliation{%
  \institution{University of Maryland}
  \department{Department of Computer Science}
  \city{College Park}
  \state{Maryland}
  \country{USA}}

\author{Nirupam Roy}
\email{niruroy@umd.edu}
\affiliation{%
  \institution{University of Maryland}
  \department{Department of Computer Science}
  \city{College Park}
  \state{Maryland}
  \country{USA}}

\begin{abstract}
Classical array processing for indoor sound source localization relies on
near free-field propagation, a dominant direct path, and an array aperture
on the order of the wavelength.
Indoors, reverberation and multipath break the first two assumptions, and
the compact arrays of robots and wearables break the third.
Most buildings, however, have a floor plan, which makes it possible to
simulate the channel from a candidate source to the receiver instead of
estimating it from the recordings alone.
Floor plans omit furniture, partitions, and other obstacles, so simulating
the plan as drawn can consistently favor a wrong location.
We present \sysname{}, which uses the floor plan as a prior rather than as
ground truth: it represents the missing geometry with Gaussian primitives
and optimizes them jointly with the source position to explain all
recordings.
Through acoustic reciprocity, a fixed set of receiver-side wave simulations
scores every candidate position at once, without knowing the emitted signal.
A penalty on added geometry keeps wrong source hypotheses from matching the
recordings by inventing structure around them.
We evaluate \sysname{} in simulation and on real recordings from Meta Aria
smart glasses.
On simulated floors where the plan alone is misled, \sysname{} gets within
\SI{1}{\meter} of the source by a median of stop 5, versus stop 8 or later
for the other methods, with a mean error near \SI{2.4}{\meter}, versus over
\SI{4}{\meter} for array-processing baselines.
On one real walk it finishes \SI{1.0}{\meter} from the source, while the
plan alone points \SI{10.4}{\meter} away.
Since physics is applied at inference time, a new building needs only its
floor plan and no training data.
\end{abstract}



\maketitle

\section{\old{Introduction}}

\old{Acoustic source localization in indoor environments is conventionally
posed as an array processing problem.
Time-difference-of-arrival methods such as
GCC-PHAT~\cite{knapp1976gcc} estimate the bearing to a source from the
relative arrival times across pairs of microphones, and steered
response power methods~\cite{dibiase2001srpphat, cobos2024srp_tutorial}
scan a grid of candidate positions and select the one that maximizes
coherent array output.
Both formulations rest on a small set of assumptions about how sound
reaches the array: that propagation is approximately free field, that
the direct path carries most of the energy, and that the array aperture
is large relative to the acoustic wavelength.
Indoor environments violate all three simultaneously.
Walls, doorways, and furniture produce multipath in which reflected
energy is comparable to the direct arrival, reverberation raises the
floor against which that arrival must be detected, and the platforms
that stand to benefit most from acoustic sensing, mobile robots and
body-worn devices, carry apertures of a few} to about twenty \old{centimeters
against wavelengths of tens of centimeters} to more than two meters.
\old{Learned localizers relax the propagation assumptions by fitting a model
to data, but they substitute a requirement that is often harder to
satisfy, namely labeled recordings gathered in the same environment
where the system will eventually operate.}

\begin{figure}[t]
  \centering
  \includegraphics[width=\columnwidth]{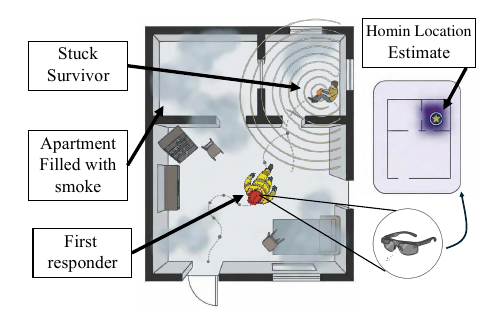}
  \caption{A representative application of \sysname{}: First responder trying to locate survivor's sound in dense smoke can use microphones on smartglasses and the floorplan to get a sound source location estimate for any unvisited apartment.}
  \vspace{-0.1in}
  \Description{}
  \label{fig:model-input}
\end{figure}

\old{Conventional indoor localization methods generally treat the
source-to-receiver acoustic channel as unknown and estimate the source
position from measurements alone. However, some information about the
propagation environment is often available. Architectural floor plans
exist for most large buildings and are routinely available to people
operating indoor localization systems. Mobile platforms can also
construct maps through SLAM\@.
Given a floor plan, we can simulate the acoustic response for a
hypothesized source position and compare the prediction with the
recording.}
Because wave propagation is reciprocal, a fixed set of simulations
launched from the receiver, nine in our implementation, yields this
prediction for every hypothesized source position at once.
Where no hypothesis explains the recording, the residual is itself
informative: it points to geometry the map does not contain, which the
system can learn rather than ignore.

\noindent {\bf \old{Core challenges.}}
\old{Three properties of the problem stand between that formulation and a
working system.
First, the map that makes the approach possible is incomplete in
precisely the respects that shape a sound field.
A floor plan records geometry, but it does not record whether a
partition is glass, brick, or drywall, and it omits furniture
altogether.}
The forward model is therefore structurally wrong, and not in the way
noise is: a missing partition or a large piece of furniture changes the
paths sound takes, so simulating the bare plan can favor the same wrong
location at every stop of a walk.
Correcting the map from the recordings is possible in principle, but a
model flexible enough to explain away the missing geometry is also
flexible enough to explain away the source.
Second, the source is not instrumented.
Its emitted waveform is unknown, so the loss cannot depend on the source
spectrum, and we require its emission times only up to one offset per
walk, as for a beacon that repeats on a stable period, so the loss cannot
depend on absolute arrival times either.
\old{Third, the space of candidate source positions is large and every
candidate must be evaluated through a physical simulation}; reciprocity evaluates all of them under the plan at once, but once the
map itself must be corrected, evaluating a candidate means optimizing
the missing geometry around it rather than running a single simulation.
The system cannot afford this for every position and must decide which
hypotheses deserve that effort.
\old{Compounding this, a single recording is consistent with many positions,
and resolving the ambiguity requires} recordings \old{taken from different
bearings}, accumulated as the receiver moves through the building.

\old{We present \sysname, a simulation-in-the-loop platform for acoustic
source localization.
Our central principle is to treat the simulator as a component
of the perception loop at inference time, rather than as a generator of
training data collected beforehand.}
A microphone array, worn by a person or carried by a robot, \old{records at its current
position.}
\sysname{} then simulates the response through the mapped geometry using
a differentiable wave solver~\cite{stanziola2023jwave}. Using acoustic
reciprocity~\cite{pierce2019acoustics}, nine receiver-launched
simulations per stop predict the full microphone array response
for every candidate source position at once.
Each candidate is scored against all recordings accumulated so far
under a loss that requires neither the emitted waveform nor absolute
emission times, only emission times known up to one offset per walk,
which yields a localization map over the entire floor.

A floor plan constrains the geometry of the forward model but omits
partitions and furniture, and geometry that is missing there can bias
the comparison at every stop toward the same wrong location, leaving the localization map no
means of recovery.
\sysname{} therefore treats the floor plan as a prior rather than as
ground truth.
For a small set of the most likely source hypotheses, it fits the
missing geometry as differentiable Gaussian
primitives~\cite{kerbl2023gaussians}, so that the simulated room
explains the recordings under each hypothesis, and it reports the
hypothesis with the lowest remaining loss plus a price on the geometry it invents.
Penalizing invented geometry keeps the correction from acquiring enough
freedom to explain away the source itself.

\old{The formulation does not require an explicit bearing estimate or
knowledge of the microphone positions. It compares the recorded and
simulated responses using measured array transfer functions, allowing
it to work with different array configurations, including body-worn
arrays whose responses are affected by the wearer.}
\old{Because the wave simulator runs at inference time, applying the
method to a new building requires a floor plan but no
building-specific training data.}

Indoor \old{search by first responders} motivates this design: \old{a rescue team
entering an unfamiliar building must locate a} source it cannot see, such
as a beacon carried by a person in need of help, which repeats a sound
with energy down to about \SI{150}{\hertz} on a stable period.
\old{Vision-based sensing degrades under smoke, dust, and darkness and fails
entirely across walls, whereas acoustic energy diffracts around corners
and passes through doorways, so a source is frequently audible well
before it becomes visible.
The setting also matches the information the formulation assumes:
responders typically have access to the building floor plan, while the
interior details that most strongly shape the sound field, the
materials of the partitions and the placement of furniture, are exactly
what the floor plan does not contain.
We deploy \sysname{} on Meta Aria smart glasses (Gen 1), a seven-microphone
wearable whose irregular array geometry and head-related response
represent the regime classical array processing handles least well, and
we} record walks through one furnished floor section, two rooms and a
corridor, whose plan shows the walls and doors but none of the furniture.
This paper takes a first step toward the search setting: the source is a
loudspeaker beacon, and the computation runs offline
(Section~\ref{sec:discussion}).

\boldparagraph{\old{Contributions.}}
\old{Our contributions in this paper are as follows:}
\squishlist
  \item \textbf{Simulation-in-the-loop localization.}
    A platform that places a differentiable wave simulator inside the
    perception loop at inference time and uses acoustic reciprocity to
    score every candidate source position with nine simulations per
    measurement, so that a source is located by testing physical
    hypotheses rather than by array processing or by a model trained in
    the deployment environment.
  \item \textbf{Learning the geometry the map is missing.}
    For each source hypothesis, differentiable Gaussian primitives are
    fitted through the wave simulator to represent partitions and
    furniture absent from the floor plan. Hypotheses are ranked by the
    remaining acoustic mismatch and a penalty on the added geometry.
  \item \old{\textbf{Array-agnostic and map-tolerant operation.}
    A formulation that} needs the array's measured transfer functions but
    not its geometry, and a floor plan of walls and doors but not the
    furniture, evaluated on simulated floors whose plans omit 2 to 12
    large objects and on a real floor section whose plan was traced by
    hand.
  \item \textbf{Evaluation in simulation and \old{on smart glasses.}}
    An implementation on Meta Aria glasses, \old{a seven-microphone wearable,
    evaluated} on 200 procedurally generated multi-room floors against the
    floor plan alone, a ceiling that knows the hidden objects, SRP-PHAT
    and I-ASM, and on three walks through one real furnished floor section.
\squishend

\section{\old{Related Work}}

\boldparagraph{Localizing sound sources indoors}
Most acoustic localization starts from array processing:
GCC-PHAT~\cite{knapp1976gcc} estimates time differences between
microphones, MUSIC~\cite{schmidt1986music} estimates directions, and
SRP-PHAT~\cite{dibiase2001srpphat, cobos2024srp_tutorial} scans candidate
positions for the strongest steered response.
These methods need a widely spaced array to estimate range as well
as direction, and they degrade when multipath is strong.
Learned localizers~\cite{grumiaux2022survey} relax these assumptions, but
they need training data from conditions close to those of deployment.
A moving receiver can also recover range by combining what it hears at
several positions.
Acoustic SLAM~\cite{evers2018aslam} maps sources and localizes a moving
array from bearings measured along its trajectory, and
I-ASM~\cite{fu2024iasm} fuses directions of arrival from several robot
positions with a particle filter.
Wang et al.~\cite{wang2025singlemic} localize a source with a single moving
microphone by fusing learned distance estimates in an extended Kalman
filter.
These systems triangulate bearings or ranges without modeling the sound
field.

Model-based methods instead compare the measurements with a propagation
model evaluated at each candidate position.
Matched-field processing does this in underwater
acoustics~\cite{bucker1976mfp, baggeroer1993mfp}, and focalization also
estimates uncertain parameters of the environment together with the
source~\cite{collins1991focalization}.
In rooms, a finite-element model of a known geometry turns localization
into a sparse inverse problem that works even around
corners~\cite{dokmanic2012roomhelps}.
Time reversal refocuses recorded sound onto its source, including
noise-like sources in a reverberant room~\cite{fink1992timereversal,
ribay2005noise}.
Full-waveform inversion in seismology recovers the medium itself by
gradient descent through a wave solver, but with sources at known
positions~\cite{tarantola1984fwi, virieux2009fwi}.
For sources out of line of sight, An et al.~\cite{an2019diffraction,
an2022diffraction} trace rays with specular reflection and UTD diffraction
through a scanned 3D mesh and reach errors of \SIrange{0.65}{0.8}{\meter}.
Boger-Lombard et al.~\cite{bogerlombard2023nlos} localize a hidden subject
around a corner from cross-correlations of ambient noise, and Sommer and
Katz~\cite{sommer2026nlos} use knife-edge diffraction so that no relay
surface is needed.
These indoor methods need precise geometry, such as a scanned mesh or
measured edge positions, while \sysname{} needs only a coarse floor plan.
Like focalization, \sysname{} estimates the environment together with the
source.
Its unknown environment, however, is free-form geometry that could explain
away the source, so \sysname{} fits it separately for each of a few source
hypotheses and charges each hypothesis for the geometry it adds.
\new

\noindent{\bf Sound, geometry, and mobile acoustic sensing.}
Sound also carries information about geometry.
Echoes in measured impulse responses reveal the shape of a
room~\cite{antonacci2012geometry, dokmanic2013echoes}, a moving device can
map walls while tracking itself~\cite{krekovic2016echoslam}, and
smartphones can build floor plans from the echoes of their own
chirps~\cite{zhou2017batmapper, pradhan2018spacemapping}.
Acoustic non-line-of-sight imaging recovers hidden objects around a corner
by inverting a wave model~\cite{lindell2019acousticnlos}.
Some systems estimate geometry and a source together.
iLocScan~\cite{zhang2014ilocscan} uses radio multipath to locate a source
while it scans the surrounding space.
VoLoc~\cite{shen2020voloc} estimates a talker's position and a nearby wall
from the voice's direct path and its echo, and MAVL~\cite{wang2021mavl}
traces voice multipath through a room that it has scanned first.
In RF, CornerRadar~\cite{yue2022cornerradar} uses the reflections implied by a LiDAR-scanned wall layout to localize people around corners.

Mobile acoustic localization systems have been developed for several
sensing tasks. MicNest~\cite{wang2022micnest} localizes landing drones
from emitted pulses, while AIM~\cite{sun2022aim} tracks drones using
propeller noise.

Other methods use reflected sound. LEAD~\cite{cai2024lead} locates
smart devices with a single speaker by using an echo from a nearby
wall. SyncEcho~\cite{murakami2024syncecho} uses echoes to estimate the
time offset required for time-of-flight localization.
Symphony~\cite{wang2020symphony} separates direct and wall-reflected
arrivals to localize multiple sources, while HearLoc~\cite{li2025hearloc}
uses multipath from a nearby known reflector for 3D localization with
a ten-centimeter array.

Specialized sensing configurations include Owlet~\cite{garg2021owlet},
which estimates direction using a calibrated 3D-printed structure over
one microphone and a second uncovered reference microphone.
PACE~\cite{cai2021pace} localizes people from footsteps, and
DeepEar~\cite{yang2024deepear} estimates multiple source azimuths with
binaural microphones. For first responders, related gunshot-localization
systems use networked or soldier-worn sensors~\cite{simon2004countersniper,
volgyesi2007shooter} and rely on synchronized nodes or helmet-mounted
arrays together with the muzzle-blast and shockwave signatures of a gunshot.

Most of these methods rely on a known signal, a simplified reflection
model, a calibrated structure, or synchronized sensors, and several
estimate only source direction. \sysname{} instead simulates wave
propagation through a floor plan, estimates missing geometry, and
localizes a source without knowing its emitted waveform.

\boldparagraph{Learned fields and Gaussian primitives}
Neural fields learn the acoustics of a room as a forward model.
NAF~\cite{luo2022naf} and INRAS~\cite{su2022inras} render impulse responses
between arbitrary emitter and listener positions, AVR~\cite{lan2024avr}
adds acoustic volume rendering, and NeRAF~\cite{brunetto2025neraf}
conditions the acoustic field on 3D scene geometry.
INFER~\cite{takawale2026infer} learns complex-valued frequency responses
with a Kramers--Kronig constraint that keeps attenuation and phase causally
consistent.
Physics-informed networks enforce the wave equation in their loss to
reconstruct sound fields from sparse microphones~\cite{pezzoli2023pinn_rir,
karakonstantis2024pinn}, and differentiable renderers recover surface
reflectivity from a few impulse responses in a known
room~\cite{wang2024diffrir}.
In radio, NeRF$^2$~\cite{zhao2023nerf2} learns a field from measurements to
synthesize training data for localization.
Gaussian splatting instead represents a scene explicitly, with anisotropic
Gaussians fitted by gradient descent~\cite{kerbl2023gaussians,
huang2024twodgs}.
Later work relocates them by Markov chain Monte
Carlo~\cite{kheradmand2024mcmc} and adds them as new views arrive in
SLAM~\cite{matsuki2024monogs, keetha2024splatam}.
Gaussians have also been fitted through X-ray~\cite{zha2024r2gaussian}, sonar~\cite{qu2025zsplat}, radio~\cite{wen2025wrfgs, yang2025gsrf}, and room-acoustic~\cite{bhosale2024avgs} forward models, and NAMS~\cite{baek2026nams} splats acoustic multipoles instead of Gaussians to synthesize room impulse responses.
These methods learn a field or scene from measurements with known
emitter positions or, for the SLAM systems, a tracked camera.
\sysname{} instead treats the source position as unknown and uses
Gaussian primitives only to represent material missing from the floor
plan. It fits separate primitives for each source hypothesis and uses
the amount of added material when comparing hypotheses.

\boldparagraph{Wave simulation at inference time}
Room-acoustic simulators often trace rays or image sources, which are
accurate when the wavelength is small compared with the scene but need a
separate model of diffraction at indoor wavelengths~\cite{an2019diffraction}.
Wave solvers capture diffraction directly.
We use j-Wave~\cite{stanziola2023jwave}, a differentiable $k$-space
pseudo-spectral solver in JAX that follows k-Wave~\cite{treeby2010kwave},
so \sysname{} can fit the missing geometry by gradient descent through the
solver.
In sensing systems, simulation has mostly been used to synthesize training
data~\cite{chen2023rfgenesis, luo2021phyaug}; \sysname{} instead runs it at
inference time, on each new recording.

\begin{figure*}[t]
  \centering
  \includegraphics[width=\textwidth]{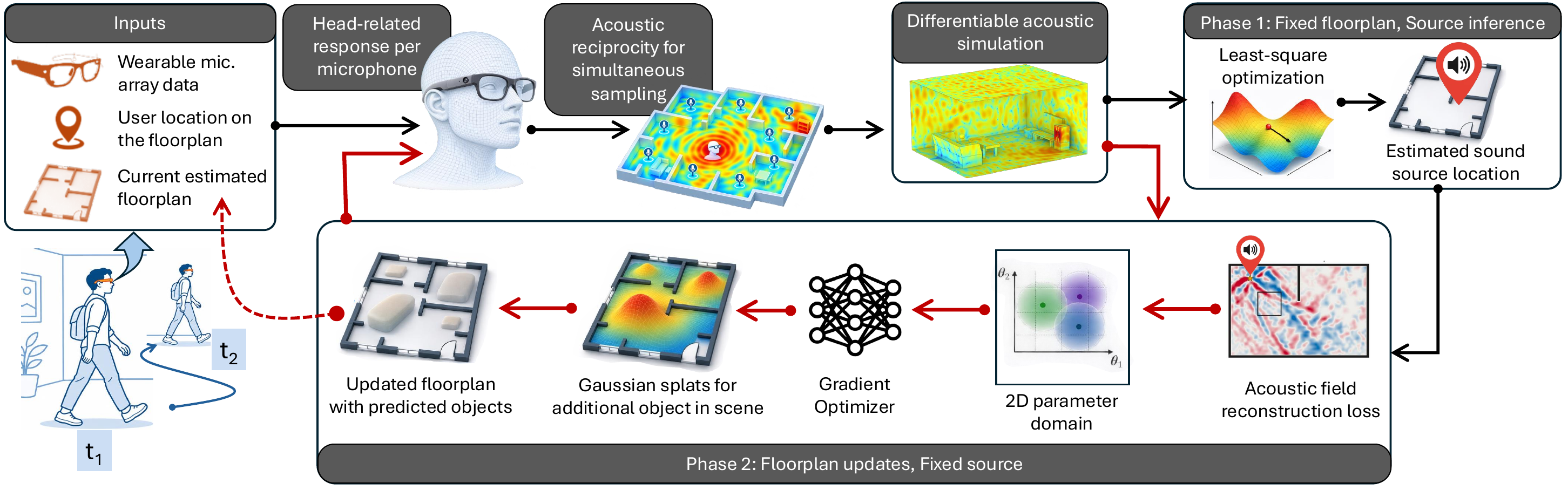}
  \caption{System pipeline. At each stop along the walk, a single
    set of nine simulations launched from the receiver scores every candidate source
    position against all recordings so far. For the most likely source
    hypotheses, \sysname{} fits the geometry the floor plan is missing as
    Gaussian primitives through the wave solver, and reports the hypothesis
    with the lowest remaining loss plus a price on the material it invents.}
  \Description{System pipeline diagram.}
  \label{fig:pipeline}
\end{figure*}


\section{\old{System Design}}

\subsection{\old{Preliminaries}}
\label{sec:prelim}

\boldparagraph{\old{Indoor acoustics.}}
\old{In a free field, a point source radiating into an unbounded homogeneous
medium produces a single expanding spherical wavefront, so the pressure
at a receiver is a delayed, attenuated copy of the emitted signal
$s(t)$,
\begin{equation}
  p(\mathbf{x}, t) \;=\;
  \frac{1}{4\pi \|\mathbf{x} - \mathbf{x}_s\|}\,
  s\!\left(t - \frac{\|\mathbf{x} - \mathbf{x}_s\|}{c_0}\right),
  \label{eq:freefield}
\end{equation}
with $\mathbf{x}_s$ the source position and $c_0$ the speed of sound in
air.
\editharsh{Classical localization methods rely on two consequences of this model.
Arrival time grows with distance, so the delay between two microphones
places the source on a hyperboloid~\cite{knapp1976gcc,dibiase2001srpphat}.
Amplitude decays as $1/r$, so received level indicates range when the
source power is known.
Both cues assume the array hears a single wavefront.}}

\old{Indoors, every bounding surface returns energy.
The receiver observes the direct arrival superposed with reflections
and edge-diffracted contributions, so the relationship between source
and receiver is no longer a delay and a gain but a linear filter,
\begin{equation}
  y(t) \;=\; \bigl(h(\mathbf{x}_s, \mathbf{x}_r) * s\bigr)(t),
  \label{eq:rir}
\end{equation}
where $h(\mathbf{x}_s, \mathbf{x}_r)$ is the room impulse response
between the two points.}
The direct-to-reverberant energy ratio \old{falls with distance, and beyond the
critical distance of the room the reverberant field dominates.
Localization then degrades in three ways.
Reflections produce correlation peaks indistinguishable in form from
the direct-path peak, making delay estimation ambiguous rather than
merely noisy.
Diffraction around door frames and furniture delivers energy from
bearings that contain no source}.
\old{
\editharsh{And when the direct path is occluded, the earliest arrival}} has been
diffracted around an edge or reflected from a surface, so an
angle-of-arrival \old{\editharsh{estimate points at}} that edge or \old{\editharsh{surface rather than at
the source.}}

\old{This multipath is not noise.
For a static scene, $h(\mathbf{x}_s, \mathbf{x}_r)$ is a deterministic
function of the geometry, the surface properties, and the two
positions, so the structure that hides the direct path is itself a
signature of where the source is, provided the geometry is known well
enough to predict it.}

\boldparagraph{\editharsh{Simulating the room response}}
\editharsh{Given the geometry, $h$ can be computed by solving the wave
equation.
In a room, the sound speed $c(\mathbf{x})$ and the density
$\rho(\mathbf{x})$ are not the same everywhere: they change between air
and walls.
The pressure $p$ then obeys}
\begin{equation}
  \nabla \!\cdot\! \left( \frac{1}{\rho(\mathbf{x})} \nabla p \right)
  \;-\;
  \frac{1}{\rho(\mathbf{x})\, c(\mathbf{x})^{2}}
  \frac{\partial^{2} p}{\partial t^{2}}
  \;=\; -\,s(\mathbf{x}, t),
  \label{eq:wave}
\end{equation}
\editharsh{where $s$ is the source.
The room enters this equation only through $c(\mathbf{x})$ and
$\rho(\mathbf{x})$.
Their product is the characteristic impedance $Z = \rho c$, and the
impedance contrast at a surface sets how much sound it reflects} at normal incidence.
\editharsh{A floor plan therefore defines the simulation once every cell is given
the properties of air or of a wall.
Another important property to note is that the response} between a point source and a receiver in a medium at rest is also reciprocal
\editharsh{$h(\mathbf{x}_s, \mathbf{x}_r) =
h(\mathbf{x}_r, \mathbf{x}_s)$~\cite{pierce2019acoustics}.
A single receiver-launched simulation provides the scalar
acoustic response for every candidate source position.
Predicting the multichannel array response additionally
requires the directional array transfer functions, as
described in Section~\ref{sec:pipeline}.}

\old{Finally, a solver of Equation~\ref{eq:wave} returns pressure at
a point, whereas a real array is not a set of ideal point receivers.
The device body, and for a wearable the listener's head and torso,
scatter incident sound and impose a response depending on both
direction and frequency, described by the array transfer function or,
for a human listener, the head-related transfer function.
We keep the two effects separate: the solver handles propagation
through the room, and the measured transfer function of the array
renders the} field around the array \old{into $M$ channels}, filtering each
direct, reflected or diffracted arrival by the array's response for its
own \old{direction in the array frame}, to the resolution of nine circular
harmonics; resolving the field by direction takes nine simulations per
receiver position instead of one (Section~\ref{sec:pipeline}).
\old{This factorization is what makes the pipeline independent of array
geometry.}

\boldparagraph{Explicit Gaussian primitives.}
\editharsh{Differentiable solvers such as j-Wave~\cite{stanziola2023jwave}
also return gradients with respect to $c(\mathbf{x})$ and
$\rho(\mathbf{x})$.
Any representation of the medium that maps smoothly onto these two
fields can therefore be fitted to recordings by gradient descent.
Gaussian splatting~\cite{kerbl2023gaussians} offers one such
representation.
It describes a scene as a set of anisotropic Gaussians, each with a mean
$\boldsymbol{\mu}_k$, a covariance
$\boldsymbol{\Sigma}_k = \mathbf{R}_k \mathbf{S}_k \mathbf{S}_k^{\top} \mathbf{R}_k^{\top}$
built from a rotation and per-axis scales, and an opacity
$\alpha_k \in [0,1]$.
In the original method, the Gaussians are composited into the color of
each pixel of an image.
The result is differentiable with respect to every parameter, so the
Gaussians can be fitted to images by gradient descent.}

\subsection{The \sysname{} pipeline}
\label{sec:overview}

\sysname{} localizes an acoustic source on a known floor plan from
recordings taken at a sequence of \emph{stops} along a walk through the
building, refining its estimate after every stop
as described in Figure~\ref{fig:pipeline}.
The system needs three things: a floor plan, an $M$-channel array whose
directional response and pose are known at each stop, and a source whose
emitted waveform is unknown but carries energy across the band the model
uses, down to about \SI{150}{\hertz}, and whose emission times are known
as described in Section~\ref{sec:pipeline}.
\old{The plan enters only as an occupancy grid. \sysname{} is agnostic to its origin and can be an
architectural drawing, a scanned evacuation plan, or} walls traced by hand, \old{as
long as it is registered, at metric scale, to the coordinate frame in
which the array poses are reported.
Everything else is a comparison between what was measured and what the
geometry predicts.} Each stop contributes one $M$-channel recording.
From the recording collected so far, \sysname{} first computes a
localization map: the loss of every candidate source cell
under the bare plan, obtained by reciprocity from a fixed number of
simulations per stop. This is independent of how many candidates there are.
Where the plan is incomplete, this map can mislead. So \sysname{} keeps a
small set of hypotheses: the best cell of the map and candidates
drawn from its other lowest minima.
From the first stop on, it fits, for each hypothesis, the geometry that the floorplan
is missing as
Gaussian primitives, so that the simulated room explains the
records under that hypothesis.
Each hypothesis then receives a score, its remaining loss plus a
penalty on the material its primitives invent, and the estimate at that
stop is the hypothesis with the lowest score.
Hypotheses that remain competitive carry their primitives to the next
stop; the others are replaced by new candidates from the updated map.

Section~\ref{sec:pipeline} develops the forward model, the record, the
loss, and the localization map.
Section~\ref{sec:geometry} describes how the missing geometry is fitted
for each hypothesis and how hypotheses are selected and ranked.

\subsection{\old{Simulation-in-the-Loop Localization}}
\label{sec:pipeline}

\begin{figure}[t]
  \centering
  \begin{minipage}[t]{0.49\columnwidth}
    \centering
    \includegraphics[width=\linewidth]{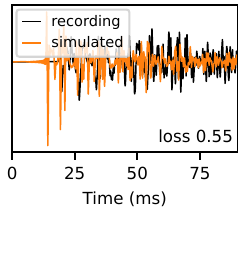}\\[1pt]
    {\footnotesize (a) One candidate}
  \end{minipage}\hfill
  \begin{minipage}[t]{0.49\columnwidth}
    \centering
    \includegraphics[width=\linewidth]{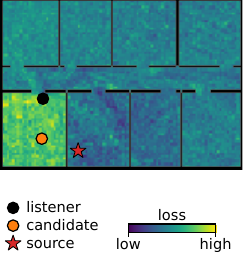}\\[1pt]
    {\footnotesize (b) Every candidate}
  \end{minipage}
  \caption{Predicting a recording at stop 5 of a walk on a simulated office floor. (a)~The recording (black) and the record
    simulated for one candidate (orange): it arrives about
    \SI{5}{\milli\second} early, with spikes the recording lacks (loss 0.55).
    (b)~The same loss for every cell; from one stop the map is still broad.
    Traces show the omnidirectional channel; the loss uses all seven
    microphones.}
  \Description{Left: two overlaid waveforms over 0 to 90 milliseconds, a
    black recording and an orange simulation with early spikes, labelled
    loss 0.55. Right: a heat map of the loss over a floor plan of eight
    rooms along a corridor; the bottom-left room, holding the listener and
    an orange candidate dot, is bright, and a red star marks the source in
    the next room. A legend lists listener, candidate and source beside a
    low-to-high loss colour bar.}
  \label{fig:predict-field}
\end{figure}

\boldparagraph{\old{Forward model}}
\old{The solver of Equation~\ref{eq:wave} runs on the occupancy grid with air
properties $(c_0,\rho_0)$ in free cells and wall properties $c_w=3c_0$ and $\rho_w=20\rho_0$ in wall cells, so that} at normal incidence an air--wall interface \old{reflects
\begin{equation}
  R^2 \;=\; \left(\frac{Z_w - Z_0}{Z_w + Z_0}\right)^{\!2} \;\approx\; \textcolor{black}{93.6\%}
  \label{eq:refl}
\end{equation}
of incident power, with $Z=\rho c$ the characteristic impedance. A perfectly
matched layer absorbs energy at the domain boundaries.}
The simulation is run on a grid of \SI{10}{\centi\meter}
cells, with a uniform volumetric damping that sets the reverberation time
of the room.
The source emits a broadband click, and every comparison is made in the
band from \SI{150}{\hertz} to \SI{1400}{\hertz}.
The recorded and simulated window sizes are decided based on the size of the building.
Material absent from the plan is represented by a \emph{material map}
$w(\mathbf{x}) \in [0,1]$, with $w=1$ on mapped walls and $w=0$ in air,
which sets the medium of every cell between the two,
\begin{equation}
  c(\mathbf{x}) = c_0 \left(\frac{c_w}{c_0}\right)^{w(\mathbf{x})}, \qquad
  \rho(\mathbf{x}) = \rho_0 \left(\frac{\rho_w}{\rho_0}\right)^{w(\mathbf{x})},
  \label{eq:medium}
\end{equation}
with $(c_w, \rho_w)$ the wall properties above.
Under the bare plan $w$ is one on walls and zero everywhere else;
Section~\ref{sec:geometry} adds material to it.
Because a two-dimensional field spreads cylindrically, simulated
amplitudes are scaled by $r^{-1/2}$, with $r$ the source--receiver
distance floored at \SI{0.3}{\meter}, to approximate spherical spreading.
The correction uses the straight-line distance, so it restores spherical
spreading for the direct path only; reflected and diffracted arrivals,
which travel farther, keep part of the slower two-dimensional decay.
In the far field, two- and three-dimensional responses otherwise differ by
a factor proportional to $f^{-1/2}$ with a constant phase, the
frequency-domain form of the $1/\sqrt{t}$ tail that follows each arrival
in two dimensions; this factor is common to every record and microphone,
so the per-frequency gain of the loss (Equation~\ref{eq:loss}) absorbs it.
Floor and ceiling reflections are not simulated: the volumetric damping
stands in for their losses, and every arrival is rendered with the array's
response in the horizontal plane.

\boldparagraph{\old{Why the array} geometry need \old{not be known.}}
\old{One property follows from the factorization introduced in
Section~\ref{sec:prelim}. The solver
predicts} the field around the array at each \old{pose, and the array's measured transfer function
renders that} field \old{into $M$ channels. Nothing in the pipeline differences
arrival times across a calibrated aperture, and no step forms a bearing.
Changing platform therefore replaces a response table and leaves the forward
model} and the loss \old{untouched, which is what allows the system to run on} any
array whose transfer functions have been measured, including \old{a wearable
whose response is shaped by the head of the person carrying it}; our
evaluation uses one such array, the seven microphones of the Aria
glasses.

\boldparagraph{\editharsh{Recording and aligning records}}
\old{At each pose the array records the arriving sound.}
Each record is a window of length $T$ that starts at the emission of the
sound.
\sysname{} never sees the emitted waveform, but it does assume that the
emission times are known up to one constant offset for the whole walk,
as they are for a periodic beacon.
The offset itself need not be known: for each candidate, \sysname{} sets
it so that no record's onset precedes the straight-line arrival from that
candidate and at least one record's onset falls exactly on it, so only the
timing of one record relative to another is taken from the data; a delay
that this leaves common to every record, as when every direct path is
blocked, is up to the window edges a linear phase per frequency, which the
per-frequency gain of the loss (Equation~\ref{eq:loss}) absorbs.
While the missing geometry is fitted (Section~\ref{sec:geometry}), a
residual shift of up to \SI{5}{\milli\second} is also fitted per record,
absorbing timing error and the extra delay of an occluded direct path.
The relative timing across the $M$ channels is never altered, so the
array pattern that carries direction is preserved.
A source that does not repeat on a known period must instead be aligned on an onset detected in the audio; this works in line of sight but misplaces the record when the direct path is blocked.

\boldparagraph{\editharsh{Predicting records by reciprocity}}
For a candidate cell $c$, we predict the $M$-channel record
that the array at stop $i$ would have captured if the source
were at $c$.

By acoustic reciprocity, simulations launched from the receiver
can predict the response for every candidate source position
at once. A single omnidirectional simulation launched from the
receiver does not capture the array's direction-dependent
response. We therefore expand the measured array transfer
functions into $2N+1$ circular harmonics. Each harmonic
excitation is launched from the receiver in a separate
simulation, and the resulting fields are combined to predict
the microphone signals. This accounts for sound arriving
from different directions, including reflected and
diffracted paths.

We use $N=4$, requiring nine simulations per stop.
For the glasses, this representation leaves
\SI{0.16}{\percent} of the transfer function's energy
on the horizontal ring unexplained at
\SI{1400}{\hertz}. The nine simulations predict all
$M$ channels for every candidate position at once
(Figure~\ref{fig:predict-field}). The number of
simulations does not depend on the number of candidates.

This reciprocal formulation is used to construct the
localization map. During geometry fitting, the source
position is fixed to a hypothesis, so we instead run
one simulation from that source and sample the resulting
field around the array at every stop. The sampled field
is decomposed into the same circular harmonics and
combined with the array transfer functions to obtain
the $M$-channel predictions. For the same material map,
both formulations give the same prediction at the
hypothesis position, up to numerical precision.

We write $\hat{\mathbf{y}}_i(f; c, w)$ for the predicted
$M$-channel spectrum at frequency $f$, for candidate
$c$ under material map $w$. Candidates are the free
cells of the grid, subsampled to
\SI{20}{\centi\meter}.

\boldparagraph{\editharsh{Loss and localization map}}
The loss compares predicted and recorded spectra over all stops so far.
Because the emitted signal is unknown, every frequency is allowed one
complex gain $a(f)$, shared by all records and microphones, that absorbs
the source's spectrum; what remains to be explained is how the arrival
differs across microphones and across stops, which is what the source
position determines.
Minimizing the residual over $a(f)$ in closed form gives
\begin{equation}
  \mathcal{L}(c; w) \;=\; 1 \;-\; \sum_{f} \pi_f\,
  \frac{\bigl|\sum_{i} \hat{\mathbf{y}}_i(f; c, w)^{\mathsf{H}}\,
        \mathbf{y}_i(f)\bigr|^{2}}
       {\sum_{i} \|\hat{\mathbf{y}}_i(f; c, w)\|^{2}\;
        \sum_{i} \|\mathbf{y}_i(f)\|^{2}},
  \label{eq:loss}
\end{equation}
where $\mathbf{y}_i(f) \in \mathbb{C}^{M}$ is the spectrum of record $i$
after its re-alignment for candidate $c$,
$\pi_f$ is the share of recorded power at frequency $f$, and every record
is scaled to unit energy and its predictions by the same factor, so each stop counts
equally however loud it was.
$\mathcal{L}$ is the fraction of recorded energy that the best-matching
prediction leaves unexplained: zero when the candidate and material map
reproduce every record up to the source spectrum, and one when they
explain nothing.
Evaluated under the bare plan for every candidate, it gives the
\emph{localization map} $\mathcal{L}(c; w_0)$, rebuilt after every stop
at the cost of that stop's simulations.

\subsection{Learning the missing geometry}
\label{sec:geometry}
\editharsh{The localization algorithm in Section~\ref{sec:pipeline}
assumes that the floor plan is completely accurate.
In practice, it is not.
A floor plan records walls, not what stands between them: furniture,
shelving, and partitions added after construction are missing.
These objects are tens of centimeters to a few meters in size, the same
scale as the wavelengths that carry indoor sound, so they block,
reflect, and diffract it.
An object near the propagation path shifts arrival times and casts
acoustic shadows, so the $h$ simulated from the plan alone is wrong.
These errors in $h$ are structured.
A missing object distorts the prediction in the same way at every stop,
so unlike random errors, these errors do not cancel out when \sysname{}
combines records from several stops.
Instead, every stop adds the same error, and the minimum of the
localization map can stay on the same wrong cell for the whole walk.}

\editharsh{To correct the prediction, \sysname{} adds the missing
material to the floor plan inside the simulation.
However, $h$ depends on both the geometry and the source position.
Changing the geometry can therefore also move the source position that
best explains the records.
With enough added material, even a wrong candidate can explain the
records: material placed next to it can reflect and redirect its sound
until the prediction matches what the array recorded.
\sysname{} therefore keeps the added material small.
It tests only a few candidate sources, adds for each one only the
material that candidate needs, and charges the candidate for every
square meter it adds.}

\boldparagraph{\editharsh{Choosing which hypotheses to fit}}
After each stop, \sysname{} keeps $N_h$ hypotheses.
The two best-scoring hypotheses of the previous stop are kept, together
with any hypothesis introduced at the previous stop whose score lies
within $\delta$ of the best, which gives every new hypothesis one more
stop to establish itself.
The remaining places are filled with the lowest separate minima of the
current localization map, at least \SI{1}{\meter} apart and at least
\SI{1}{\meter} from every kept hypothesis and from every cell fitted in
the last three stops, so that the set keeps exploring as the map changes
while a discarded cell can return once the evidence has moved.
The best cell of the current localization map, the answer of the floor
plan alone, is always a hypothesis or lies within \SI{1}{\meter} of one:
if no kept hypothesis is that close, the cell becomes a hypothesis even if
it was fitted in the last three stops, and if no place is free, the kept
hypothesis with the worst score gives up its place.
Geometry is fitted from the first stop on, so the estimate is a fitted
hypothesis at every stop.

\boldparagraph{Primitives and the material map.}
\editharsh{The geometry a hypothesis adds is a set of Gaussian primitives.
We use primitives instead of a dense grid or a coordinate network because
they are sparse and spatially local: they place material only where the
records call for it, and a primitive that is not needed can be removed
outright.
Where Gaussian splatting composites color, \sysname{} composites material.
At every cell, the primitives set how much solid is present, which places
the cell's $c(\mathbf{x})$ and $\rho(\mathbf{x})$ between those of air and
of a wall.
Their footprints are composited into the material map,}
\begin{equation}
  \begin{split}
  w(\mathbf{x}) &= w_0(\mathbf{x}) \;+\; \bigl(1 - w_0(\mathbf{x})\bigr)
  \Bigl(1 - \prod_{k} \bigl(1 - \alpha_k\, G_k(\mathbf{x})\bigr)\Bigr),\\
  G_k(\mathbf{x}) &= e^{-\frac{1}{2}(\mathbf{x}-\boldsymbol{\mu}_k)^{\!\top}
  \boldsymbol{\Sigma}_k^{-1}(\mathbf{x}-\boldsymbol{\mu}_k)},
  \end{split}
  \label{eq:material}
\end{equation}
where $w_0$ is the bare plan, so a cell becomes solid as soon as any
primitive covering it is opaque, and Equation~\ref{eq:medium} turns $w$
into the medium of the simulation.
As in Gaussian splatting~\cite{kerbl2023gaussians}, each footprint
$\alpha_k G_k$ is capped at 0.99 and dropped below a small threshold
($2\times10^{-4}$ here), and every covariance is widened by
$0.3\,\Delta x^2$, with $\Delta x$ the cell size, a low-pass filter that
keeps every footprint at least about half a cell wide.
Two kinds of cells are known to be air and are held at $w=0$: those
within \SI{0.5}{\meter} of a stop, where the person stood, and those
within \SI{0.3}{\meter} of the hypothesized source itself.

\begin{figure*}[t]
  \centering
  \includegraphics[width=\textwidth]{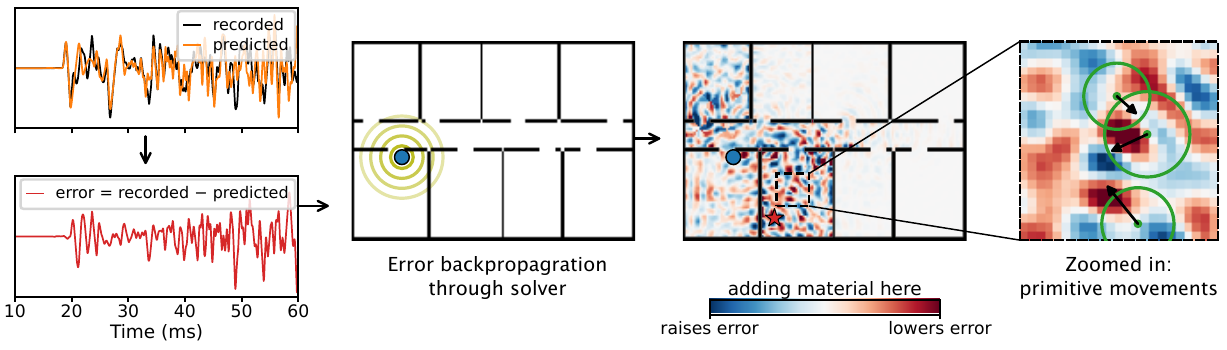}\\[2pt]
  {\setlength{\unitlength}{\textwidth}\footnotesize
  \begin{picture}(1,0.02)
    \put(0.129,0.02){\makebox(0,0)[t]{\parbox[t]{0.26\textwidth}{\centering
      (a)}}}
    \put(0.403,0.02){\makebox(0,0)[t]{\parbox[t]{0.26\textwidth}{\centering
      (b)}}}
    \put(0.681,0.02){\makebox(0,0)[t]{\parbox[t]{0.25\textwidth}{\centering
      (c)}}}
    \put(0.913,0.02){\makebox(0,0)[t]{\parbox[t]{0.174\textwidth}{\centering
      (d)}}}
  \end{picture}}
  \caption{How the fit decides where to add material. (a)~The error is the
    difference between the recorded and the simulated record; (b)~it is sent
    back through the solver from the array (rings), (c)~giving a map of where
    adding material lowers (red) or raises (blue) the error. (d)~Each
    primitive (green) moves along this map; arrows show its next 20
    iterations, three times longer.}
  \Description{Left: a recorded and a predicted waveform and, below, their
    difference. Middle: rings spreading from the array through a floor plan
    of eight rooms along a corridor. Right: a red and blue map over the same
    floor, and an enlarged patch in which green circles move along arrows
    toward red.}
  \label{fig:errmap}
\end{figure*}

\begin{figure*}[t]
  \centering
  \begin{minipage}[c]{0.264\textwidth}
    \centering
    \includegraphics[width=\linewidth]{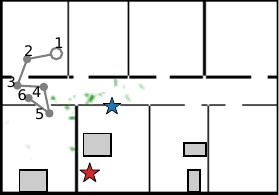}\\[1pt]
    {\footnotesize (a) Hypothesis 1: \SI{5.1}{\meter} from the source\\
      loss 0.51\,$\rightarrow$\,\textbf{0.47}\par}
  \end{minipage}\hfill
  \begin{minipage}[c]{0.264\textwidth}
    \centering
    \includegraphics[width=\linewidth]{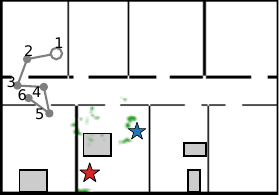}\\[1pt]
    {\footnotesize (b) Hypothesis 2: \SI{4.5}{\meter} from the source\\
      loss 0.49\,$\rightarrow$\,\textbf{0.32}\par}
  \end{minipage}\hfill
  \begin{minipage}[c]{0.264\textwidth}
    \centering
    \includegraphics[width=\linewidth]{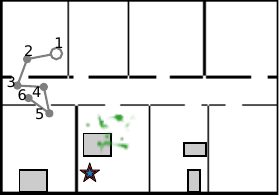}\\[1pt]
    {\footnotesize (c) Hypothesis 3: at the source (chosen)\\
      loss 0.51\,$\rightarrow$\,\textbf{0.26}\par}
  \end{minipage}\hfill
  \begin{minipage}[c]{0.177\textwidth}
    \centering
    \includegraphics[width=\linewidth]{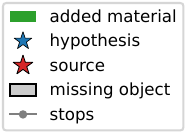}
  \end{minipage}
  \caption{Three hypotheses fitted at stop 6 of the walk of
    Figure~\ref{fig:predict-field}, from the worst fit to the best; under each,
    the loss before $\rightarrow$ after adding material. Far from the source
    (a), the material spreads in the corridor and barely helps; at the source
    (c), it wraps the missing block and lowers the loss the most, so (c) has
    the lowest score (Equation~\ref{eq:score}) and is chosen.}
  \Description{Three copies of a floor plan of eight rooms along a
    corridor, with a walk of six numbered stops. In each, a blue star marks
    a hypothesis and green specks the material its fit adds: along the
    corridor for the hypothesis 5.1 meters from the red source star, partly
    around the grey block for the one 4.5 meters away, and around the block
    next to the source for the hypothesis at the source. Under each, the
    loss falls from 0.51 to 0.47, from 0.49 to 0.32, and from 0.51 to 0.26.
    A legend lists added material, hypothesis, source, missing object and
    stops.}
  \label{fig:geometry-fit}
\end{figure*}

\boldparagraph{\editharsh{Fitting primitives through the solver}}
For a hypothesis $h$, the primitives are fitted with Adam by
minimizing the score in Equation~\ref{eq:score}, which combines the
loss $\mathcal{L}(h; w)$ from Equation~\ref{eq:loss} with the material
penalty $\lambda A(w)$. Gradients are computed through the
differentiable wave solver.
The penalty is applied during optimization, not only when comparing
hypotheses. Without it, the optimizer reduces the loss by adding
material across an area of 6 to 43\,\si{\square\meter}, and an incorrect
source hypothesis can obtain a lower loss than the true one.
With the penalty, the median added area is
\SI{0.65}{\square\meter}, and the maximum is
\SI{1.53}{\square\meter} over the 7188 fits of the 200 benchmark walks
(Section~\ref{sec:eval-sim}).
Each iteration renders the primitives into the material map
and runs one wave simulation from the hypothesized source.
The resulting field is sampled around the array at every
stop and converted into $M$-channel predictions using the
circular-harmonic representation and measured array transfer
functions. The predictions are compared with all accumulated
records, and gradients are propagated through the solver
to update the primitives.
The gradient of the loss with respect to the material map,
$\partial \mathcal{L}/\partial w(\mathbf{x})$, is a map of where adding
material would explain the records better and where it would not
(Figure~\ref{fig:errmap}). The
chain rule turns it into a gradient for every primitive's center, shape,
and opacity, and the primitives move, grow, and fade along it.
The optimization follows the Gaussian splatting
~\cite{kerbl2023gaussians}.
A new hypothesis starts from primitives placed uniformly over the free
space at opacity 0.005. Even these faint primitives change the predictions, raising the loss at the start of a fit by a median of 0.09 above that of the bare plan.
During optimization, primitives with large positional gradients are
cloned when small and split when large, nearly transparent ones are
pruned, and their opacities are periodically reset. At each reset, the faintest
90\,\% of the primitives are relocated next to the most opaque 10\,\%, chosen in proportion to opacity~\cite{kheradmand2024mcmc},
so that capacity moves to where material is needed.
The loss is first restricted to \SIrange{150}{350}{\hertz} and then widened, through \SI{700}{\hertz},
to the full band, the acoustic counterpart of the coarse-to-fine schedule
of image-based splatting: low frequencies diffract around obstacles and
constrain where large material must be, while higher frequencies resolve
its edges.
A hypothesis that survives to the next stop keeps its primitives and
continues from them for a short fit that includes the new record, while
a new hypothesis is fitted from scratch for longer.

\boldparagraph{\editharsh{Ranking by loss and material}}
With enough material, almost any candidate can be made to explain the
records, so the remaining loss alone cannot decide between hypotheses.
Each hypothesis is instead scored by
\begin{equation}
  \begin{split}
  S(h) &= \mathcal{L}(h; w_h) \;+\; \lambda\, A(w_h),\\
  A(w_h) &= \sum_{\mathbf{x}} \bigl(w_h(\mathbf{x}) - w_0(\mathbf{x})\bigr)\,\Delta x^2,
  \end{split}
  \label{eq:score}
\end{equation}
where $A$ is the area of material the hypothesis invents and $\lambda$
its price per square meter; the same price governs the fit above, and
the estimate at each stop is the hypothesis with the lowest score
(Figure~\ref{fig:geometry-fit}).
The true source explains the records with a compact piece of material
where the plan is missing an object (over the benchmark walks, a fit within \SI{0.5}{\meter} of the source
places a median of 41\,\% of its material on the hidden objects and the
other fits 16\,\%, while those objects cover a median of 8\,\% of the free
floor), whereas a wrong hypothesis either leaves the records
unexplained or, if allowed, buys its fit with material spread across the
room.
The penalty is what keeps the correction from explaining away the source
itself.
With the price inside the fit, competing hypotheses invent similar amounts
of material (medians \SI{0.63}{\square\meter} for a hypothesis within
\SI{0.5}{\meter} of the source and \SI{0.74}{\square\meter} for those more
than \SI{1}{\meter} away), so in the benchmark walks the lowest score falls
on the hypothesis with the lowest remaining loss at 91\,\% of stops; where
a hypothesis within \SI{0.5}{\meter} of the source competes with
hypotheses more than \SI{1}{\meter} away, it has the lowest loss at
64\,\% of those stops and the lowest score at 72\,\%.

\boldparagraph{\editharsh{An estimate at every stop}}
Every new record changes the localization map and every hypothesis's
fit, so the estimate is refreshed after each stop.
\sysname{} does not decide when to stop: it reports an estimate after
every stop of the walk, and the evaluation follows predefined walks of a
fixed number of stops (Section~\ref{sec:eval}), so that the error can be
read at any point along the way and compared with the floor plan alone
at the same stop.

\section{\old{Evaluation}}
\label{sec:eval}

\sysname{} is asked to find a source it never sees, from recordings
gathered along a walk, in buildings whose floor plans omit the objects
that shape the sound.
In simulation, on 200 floors in five families whose plans omit 2 to 12
large objects, the test is sharpest on the 75 where the plan alone often
errs but its localization map holds the source among its three lowest
minima at three or more stops.
On these, \sysname{} comes within \SI{1}{\meter} of the source on every
floor, against 68 for the plan alone, by a median of stop 5 of a 12-stop
walk instead of stop 8, and its error averaged over the walk is
\SI{2.38}{\meter}, against \SI{2.82}{\meter} for the plan alone and
4.08--\SI{4.57}{\meter} for the two array-processing baselines.
Over all 197 floors with a complete walk, it comes within \SI{1}{\meter}
on 179, against 155 for the plan alone, 115 for SRP-PHAT and 95 for
I-ASM, and gets there sooner than the plan alone on 83 floors and later on
19; the plan alone ends within \SI{1}{\meter} about as often (139 against
135 floors).
On real recordings from smart glasses, with the same settings, its mean
error over two runs is lower than that of the floor plan alone on two
walks (2.32 and \SI{3.48}{\meter} against 4.11 and \SI{7.07}{\meter}) and
level on a third (2.34 against \SI{2.40}{\meter}). On a walk through
another room and a corridor, it ends \SI{1.0}{\meter} from the sound
source, while the floor-plan-only estimate ends
\SI{10.4}{\meter} away.
The rest of this section describes the setup, compares \sysname{} with
the floor plan alone, with a ceiling that knows the hidden objects, and with
array-processing baselines, shows how the estimate sharpens as stops
accumulate, and isolates which design choices carry the outcome.

\old{We evaluate in two settings.}
The first is simulation, which buys exact ground truth and control over
difficulty: recordings are synthesized by the wave solver in layouts
that contain objects absent from the floor plan the system is given.
Apart from those objects, the simulated world and the model share the
same physics: the records are synthesized by the same solver, on the same
grid and with the same wall material, damping, array model and source
pulse that \sysname{} uses to score them, and they carry only a
band-limited noise floor \SI{80}{\decibel} below their peak.
The simulation therefore isolates the effect of the missing geometry; it
does not test the model's own approximations (two dimensions, one wall
material, uniform damping, the array model, the source waveform), which
only the real recordings test.
The second is real recordings, collected with a head-worn array while a
person walks the building.

\begin{figure*}[t]
  \centering
  \begin{subfigure}[b]{0.161\textwidth}\includegraphics[width=\linewidth]{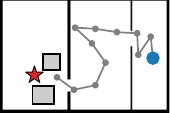}\caption{2--3 rooms}\end{subfigure}\hfill
  \begin{subfigure}[b]{0.161\textwidth}\includegraphics[width=\linewidth]{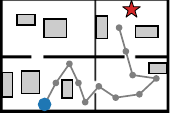}\caption{Small apartment}\end{subfigure}\hfill
  \begin{subfigure}[b]{0.215\textwidth}\includegraphics[width=\linewidth]{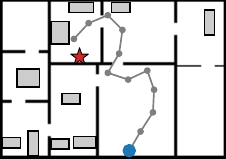}\caption{Apartment}\end{subfigure}\hfill
  \begin{subfigure}[b]{0.215\textwidth}\includegraphics[width=\linewidth]{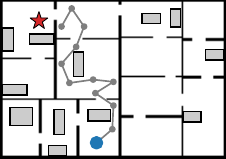}\caption{Large apartment}\end{subfigure}\hfill
  \begin{subfigure}[b]{0.215\textwidth}\includegraphics[width=\linewidth]{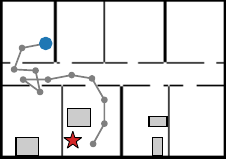}\caption{Office}\end{subfigure}\\[2pt]
  \includegraphics[width=\textwidth]{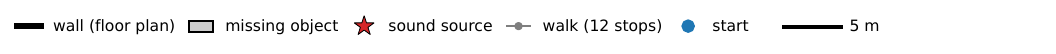}
  \caption{One floor per benchmark family: (a, b)
    $15\times10$\,\si{\meter}, (c--e) $20\times14$\,\si{\meter}. The office (e)
    is the floor of
    Figures~\ref{fig:predict-field}--\ref{fig:geometry-fit} and~\ref{fig:splats-walk}.}
  \Description{Five floor plans, two small and three large, each with grey hidden objects, a red star for the source, and
    a grey walk of 12 stops that starts at a blue dot.}
    \vspace{-0.1in}
  \label{fig:sim-families}
\end{figure*}

\boldparagraph{Reference points}
We compare three ways of reading the same records.
The \emph{floor plan alone} reports the minimum of the localization map,
$\arg\min_c \mathcal{L}(c; w_0)$, which scores every candidate under the
floor plan as given; it is \sysname{} without primitives.
\emph{\sysname{}} reports the hypothesis with the lowest score
(Equation~\ref{eq:score}).
The \emph{objects-known ceiling} reports the minimum of the same map
computed with the hidden objects included, the error that remains when
the geometry is known exactly, and therefore the best that learning the
missing geometry could achieve from the same records.
Throughout, a \emph{stop} is one recording position, a \emph{record} the
$M$-channel window captured there, and a \emph{candidate} a cell that
could hold the source (Section~\ref{sec:overview}).

\subsection{\old{Simulation setup}}
\label{sec:eval-sim}

\boldparagraph{\editharsh{Benchmark floors and hidden objects}}
We evaluate on 200 procedurally generated floors, 40 in each of five
families; each floor pairs the plan given to the system with a world that
adds objects the plan omits.
\emph{Two or three rooms}: a $15\times10$\,\si{\meter} floor divided by one
or two walls with doorways, with two to four blocks (sides
1.4--\SI{2.4}{\meter}) in the source's room, at least one of them near the
line from the source to its doorway.
\emph{Small apartment}: a $15\times10$\,\si{\meter} floor of four to six
rooms with eight pieces of furniture.
\emph{Apartment} and \emph{large apartment}: $20\times14$\,\si{\meter}
floors of 6--12 and 10--16 rooms, with 9--10 and 10--12 pieces.
\emph{Office}: a $20\times14$\,\si{\meter} floor of seven or eight rooms
along a corridor, with two to seven pieces, one of them between the
source, deep in its room, and the room's door.
The pieces are beds, sofas, tables and kitchen islands with sides of
0.9--\SI{2.2}{\meter}, against a wall or free-standing, clear of the doors
and at least \SI{1}{\meter} from the source.
Every hidden object has the acoustic properties of the mapped walls.
A floor covers 150 or \SI{280}{\square\meter}, walls included
(134--\SI{258}{\square\meter} of free floor), and hides 2 to 12 objects
covering 4.5--\SI{28.8}{\square\meter} in all.
Figure~\ref{fig:sim-families} shows one floor per family.

\boldparagraph{\editharsh{Walks and synthesized records}}
Each floor has one walk of 12 stops, fixed in advance and the same for
every system; \sysname{} does not choose where to go.
The walk starts 10.6--\SI{13.6}{\meter} ($15\times10$\,\si{\meter} floors)
or 15.4--\SI{16.6}{\meter} ($20\times14$\,\si{\meter} floors) of walking
distance from the source, moves in steps of 1.8--\SI{2.2}{\meter} that
cross no wall or object, with every stop at least \SI{0.5}{\meter} from
both, and ends 1.5--\SI{2.2}{\meter} from the source.
On the apartment and large-apartment families it approaches the source at
an even pace from the first stop; on the two-or-three-room,
small-apartment and office families its first 8, 8 and 6 stops stay out
of sight of the source and above about 60\,\% of the starting distance
(in practice the first 8 to 11 stops are out of sight), and the remaining
stops approach at an even pace.
Of 400 random attempts at such a walk, the one whose last six stops
surround the source over the widest angle is kept, and the head yaw at
every stop is drawn at random.
The source is out of sight from a median of 10 of the 12 stops, and the
straight line to it crosses a hidden object at a median of 5.
At each stop the record is synthesized in the true world, hidden objects
included, and rendered to the seven channels of the array through its
transfer functions.
The source is the model's own click, a Gaussian pulse of
\SI{0.2}{\milli\second}, whose emission times are known to the system up
to one offset per walk (Section~\ref{sec:pipeline}); the benchmark
therefore does not test a waveform that differs from the model's, which
the real recordings do.
Each floor is walked once, with one random start of the primitives.

\boldparagraph{\editharsh{Screening floors by difficulty}}
Whether a floor can test the primitives is decided before any fit, from a
walk of the floor plan alone along the same path.
A floor is \emph{trivial} when the plan alone is closer than
\SI{1}{\meter} to the source at 8 or more of stops 3--12;
\emph{reachable} when it is not, but one of the three lowest separate
minima of its localization map lies within \SI{0.5}{\meter} of the source
at 3 or more of the 12 stops, so that a hypothesis can be placed there;
and \emph{unreachable} otherwise.
Of the 200 floors, 57 are trivial, 75 reachable and 68 unreachable (per
family, from two or three rooms to office: 7/11/22, 9/18/13, 19/14/7,
19/13/8 and 3/19/18).

\boldparagraph{\old{Parameters}}
Table~\ref{tab:params} in Appendix~\ref{app:params} lists the settings of
every walk; the real recordings use the same ones
(Section~\ref{sec:eval-setup}).
The recording window grows with the floor: $T$ is set from the longest
side $L$ of the floor, walls included, as
$T = \max(\SI{80}{\milli\second},\ \SI{80}{\milli\second} \cdot L / \SI{12}{\meter})$,
so that sound travels about $2.3\,L$ within each record
($T = \SI{100}{\milli\second}$ on the $15\times10$\,\si{\meter} floors,
\SI{133}{\milli\second} on the $20\times14$\,\si{\meter} floors and
\SI{115}{\milli\second} on the real floor).
The number of primitives at the start and their cap grow with the floor
area, walls included: about 3 and 10--11 per \si{\square\meter}.

\boldparagraph{\old{Baselines}}
SRP-PHAT~\cite{dibiase2001srpphat} and I-ASM~\cite{fu2024iasm} receive
the same records, poses and candidate cells as \sysname{} and report an
estimate after every stop.
Both use a \SI{5}{\milli\second} window after each record's detected
onset, in the band \SIrange{150}{1400}{\hertz}, a length chosen for them
in line-of-sight checks against longer windows up to \sysname{}'s record
window.
SRP-PHAT sums the phase-transform steered response of the 21 microphone
pairs over all stops so far, with near-field steering from a point
geometry of the seven microphones fitted to the measured transfer
functions, and reports the candidate with the highest response.
I-ASM estimates one bearing per record from an angular spectrum steered
by the measured transfer functions over 48 directions and fuses the
bearings with a particle filter over the candidates (5000 particles,
\SI{10}{\degree} bearing noise); its estimate is the filter's mean.
Neither is given information \sysname{} does not use, and neither uses
the emission times.

\subsection{Real-world setup}
\label{sec:eval-setup}
\begin{figure}[t]
  \centering
  \begin{subfigure}[t]{0.32\columnwidth}\includegraphics[width=\linewidth]{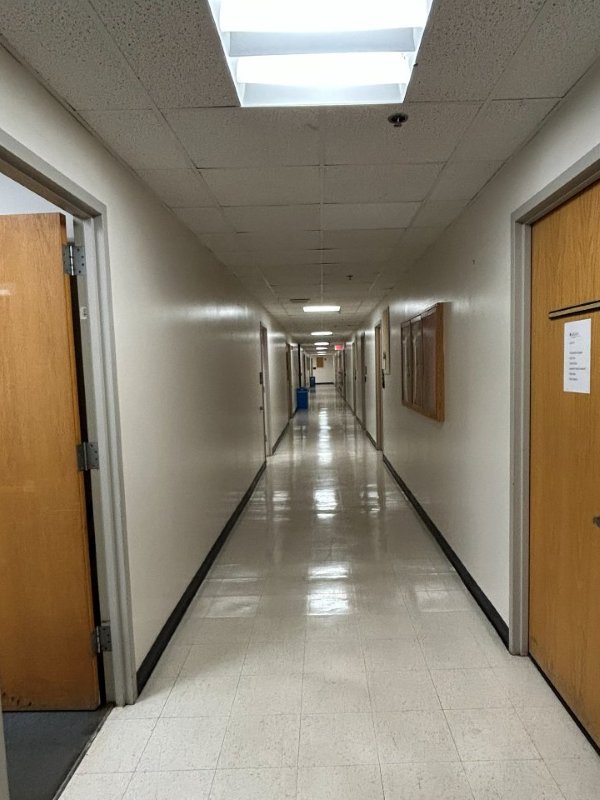}\caption{Corridor}\end{subfigure}\hfill
  \begin{subfigure}[t]{0.32\columnwidth}\includegraphics[width=\linewidth]{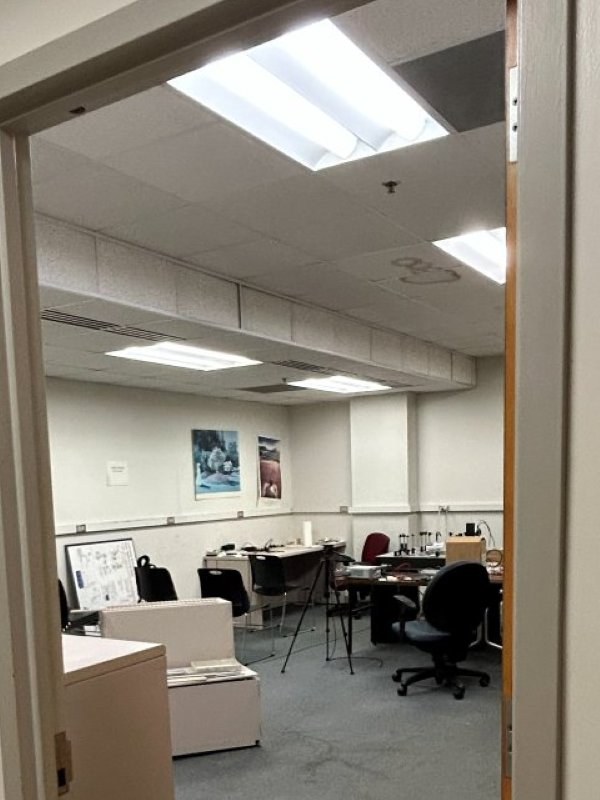}\caption{Room, from the corridor}\end{subfigure}\hfill
  \begin{subfigure}[t]{0.32\columnwidth}\includegraphics[width=\linewidth]{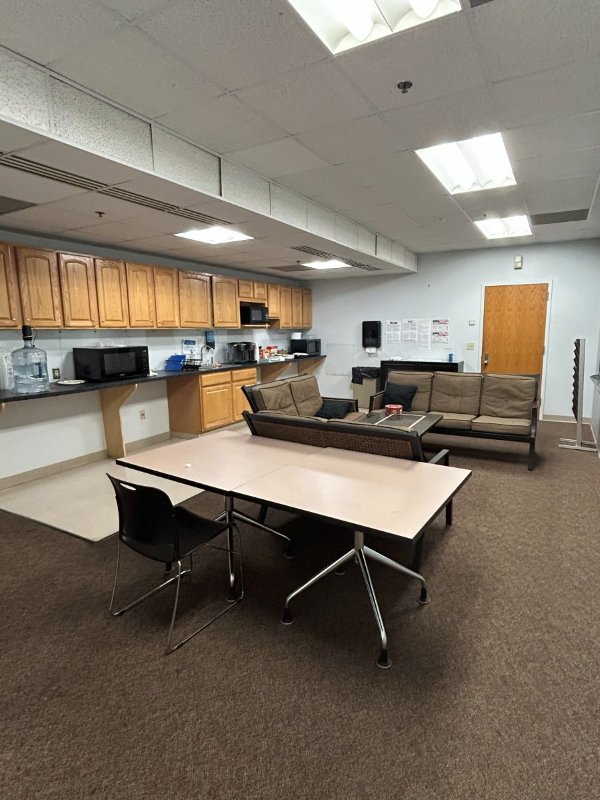}\caption{The other room}\end{subfigure}
  \caption{The real floor section: a corridor and two furnished rooms. The
    floor plan given to \sysname{} shows only the walls and doors.}
  \Description{Three photos: a long corridor with doors on both sides; a
    furnished room seen through its doorway, with desks, chairs and a
    tripod; and a second room with a kitchen counter, sofas and a table.}
  \label{fig:real-env}
\end{figure}

We recorded with Meta Aria glasses (Gen~1), whose seven microphones
sample at \SI{48}{\kilo\hertz}.
Head poses come from the glasses' multi-session SLAM (Machine Perception
Services), which places all recordings in one frame, and the yaw at a stop
is the device's forward direction.
The array response is the measured transfer function of the Aria array on
a horizontal ring of directions, and the recorded channels are reordered
to the channel order of that table.
The environment is one floor section of about $17\times11$\,\si{\meter}:
two furnished rooms joined by a door, and a corridor
(Figure~\ref{fig:real-env}).
Its floor plan, walls and doors only, was traced by hand over a top view of
the SLAM map; the furniture was not traced, and apart from the head poses
nothing from the SLAM reconstruction is an input.
The candidates are the free cells of the traced floor, 2507 in all.

A loudspeaker played a beacon, a \SI{5}{\milli\second} exponential sweep
from 80 to \SI{2500}{\hertz}, once per second; each play of the beacon
starts with three marker pulses.
\sysname{} is not given this waveform; its model emits the click of the
simulations.
The loudspeaker's period differs from \SI{1}{\second} by $-107$ to
$-134$\,ppm, measured for each play from its marker pulses and from
returns of the wearer to the same spot, so the emission times come from a
period fitted to each play and are known up to one offset per walk, as
Section~\ref{sec:pipeline} assumes.
The loudspeaker stood at one of two spots: A, in the open on a shelf by a
wall, and B, on the floor inside a cabinet behind a shelf.
Ground truth is the spot marked on the SLAM map.

The wearer walked without stopping, and a stop is one beacon period along
the walk.
Three walks are evaluated (Table~\ref{tab:real}).
Walk~1 stays in the room opposite speaker A, 4.9--\SI{10.5}{\meter} from it
(14 stops, every fifth period); Walk~2 leads from that room into the
corridor and back, 5.2--\SI{12.4}{\meter} from speaker A (15 stops, every
sixth period); Walk~3 starts in the room of speaker A,
\SI{13.7}{\meter} from speaker B, and ends \SI{1.6}{\meter} from it (14
stops), using, from its farthest point on, every third period whose beacon
stands at least \SI{18}{\decibel} above the noise with its own detected
onset.
A record with such a beacon is cut at its own onset, and these onsets set the one unknown offset; the others, 6 of the 15 on Walk~2, are cut where the fitted period places the beacon.

\sysname{} runs with the settings of Table~\ref{tab:params}, unchanged,
which give $T = \SI{115}{\milli\second}$ and 571 / 2112 primitives on this
\SI{17.3}{\meter} floor.
Each walk is run twice, with two random starts of the primitives.

\subsection{\old{Metrics}}
\label{sec:eval-metrics}

\boldparagraph{\old{Localization error}}
\old{The} error at a stop \old{is the distance on the floor between the} reported
position and the source, and the estimate is within \SI{1}{\meter} when
this distance is at most \SI{1}{\meter}.
Every system reports an estimate after every stop, so a walk yields one
error per stop, which we summarize per walk by five numbers: whether the
estimate comes within \SI{1}{\meter} of the source at some stop, the first
stop at which it does, the mean error over the stops, the number of stops
within \SI{1}{\meter}, and whether the last stop is within
\SI{1}{\meter}.
Because every simulated walk ends close to the source, any system tends
to improve along it, so the last stop alone says little; the first stop
within \SI{1}{\meter} measures the central claim, that learning the
missing geometry finds the source sooner than the floor plan alone, and
the mean error weighs every stop of the walk equally.
Across floors we also report the share found by each stop.

\boldparagraph{Groups and tests}
Simulation results are given per screening group
(Section~\ref{sec:eval-sim}): trivial floors test whether the primitives
do harm, reachable floors whether they find the source sooner than the
floor plan alone, and unreachable floors show what remains when the
source is rarely among the hypotheses the map proposes.
Every comparison is paired, on the same floors and records: a sign test
on the first stop within \SI{1}{\meter}, where a floor never found counts
as found after the last stop, and a Wilcoxon signed-rank test on the mean
error.
Each real walk is reported for both of its runs.

\boldparagraph{Recovered geometry and cost}
For the winning hypothesis we report the area of material it invents and
the share of that material that lies on a hidden object; the primitives
add what the records require rather than rebuild the objects, so we
report where the material goes, not how much of each object it covers.
Cost is the wall-clock time per stop, split between the localization map
and the geometry fits.

\subsection{Simulation results}
\label{sec:eval-results-sim}

Table~\ref{tab:sim} compares the systems on the 75 reachable floors, on
the same records.
With the hidden objects drawn into the plan, the minimum of the
localization map lies on the source at every stop of all 200 floors:
since the records and the model differ only in those objects, every error
of the floor plan alone is caused by the objects missing from it.

\begin{table}[t]
  \centering
  \caption{Simulation results on the 75 reachable floors, where the floor plan
    alone errs but a hypothesis can reach the source; same records for every system. Mean error:
    over the 12 stops. Within \SI{1}{\meter} of the source: Floors reached at
    some stop; median First stop; mean number of Stops; floors there At stop
    12. Objects known: the plan with the hidden objects drawn in. Bold: best
    of the four systems.}
  \label{tab:sim}
  \small
  \setlength{\tabcolsep}{3pt}
  \begin{tabular}{@{}l ccccc@{}}
    \toprule
     & & \multicolumn{4}{c}{Within \SI{1}{\meter} of the source} \\
    \cmidrule(l){3-6}
     & \begin{tabular}[b]{@{}c@{}}Mean\\error (m)\end{tabular}
     & Floors
     & \begin{tabular}[b]{@{}c@{}}First\\stop\end{tabular}
     & \begin{tabular}[b]{@{}c@{}}Stops\\(of 12)\end{tabular}
     & \begin{tabular}[b]{@{}c@{}}At\\stop 12\end{tabular} \\
    \midrule
    \sysname{}       & \textbf{2.38} & \textbf{75} & \textbf{5} & \textbf{4.5} & 62 \\
    Floor plan alone & 2.82 & 68 & 8 & 3.7 & \textbf{64} \\
    SRP-PHAT         & 4.57 & 41 & 11 & 1.2 & 35 \\
    I-ASM            & 4.08 & 32 & 8 & 1.2 & 24 \\
    \midrule
    Objects known    & 0.00 & 75 & 1 & 12.0 & 75 \\
    \bottomrule
  \end{tabular}
\end{table}

\begin{figure}[t]
  \centering
  \includegraphics[width=0.8\columnwidth]{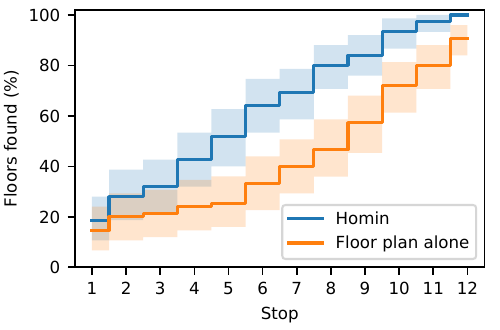}
  \caption{Share of the 75 reachable floors on which the estimate has come
    within \SI{1}{\meter} of the source by each stop. Bands: 95\,\% bootstrap
    intervals.}
  \Description{Two rising step curves over stops 1 to 12. The curve for
    Homin lies above the floor plan's at every stop and reaches 100 percent
    at stop 12; the floor plan reaches 91 percent.}
  \label{fig:found-by-stop}
\end{figure}

On the 75 reachable floors, \sysname{} comes within \SI{1}{\meter} of the
source on every floor, at a median of stop 5, and the floor plan alone on
68 floors, at a median of stop 8.
Paired by floor, \sysname{} gets there sooner on 43 floors, at the same
stop on 25 and later on 7 (sign test, $p = 2\times10^{-7}$).
Figure~\ref{fig:found-by-stop} shows the share of floors found by each
stop: 64\,\% against 33\,\% by stop 6, 84\,\% against 57\,\% by stop 9,
and 100\,\% against 91\,\% by stop 12.
Averaged over the 12 stops, the error is \SI{2.38}{\meter} against
\SI{2.82}{\meter} (Wilcoxon, $p = 2\times10^{-4}$), and \sysname{} is
within \SI{1}{\meter} at 4.5 of the 12 stops against 3.7.
The gain lies in the middle of the walk: at the last stop,
1.5--\SI{2.2}{\meter} from the source, the floor plan alone ends within
\SI{1}{\meter} on 64 floors and \sysname{} on 62.
By family, \sysname{} has the lower mean error on the reachable floors of
four families (two or three rooms \SI{1.67}{\meter} against
\SI{2.28}{\meter}, small apartment 2.46 against 2.78, apartment 2.75
against 3.12, office 2.03 against \SI{2.96}{\meter}) and the higher on
the large apartments (3.01 against \SI{2.79}{\meter}).
SRP-PHAT and I-ASM, given the same records, average \SI{4.57}{\meter}
and \SI{4.08}{\meter}, come within \SI{1}{\meter} on 41 and 32 of the 75
floors, and end there on 35 and 24 ($p < 10^{-7}$ against \sysname{} for
the mean error).

\begin{figure}[t]
  \centering
  \begin{subfigure}[t]{0.49\columnwidth}\includegraphics[width=\linewidth]{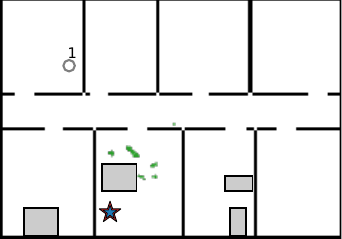}\caption{Stop 1}\end{subfigure}\hfill
  \begin{subfigure}[t]{0.49\columnwidth}\includegraphics[width=\linewidth]{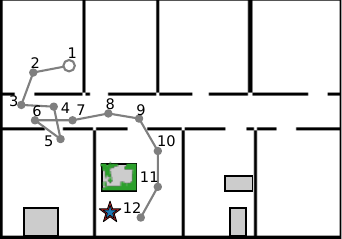}\caption{Stop 12}\end{subfigure}\\[2pt]
  {\footnotesize\setlength{\fboxsep}{0pt}\setlength{\fboxrule}{0.4pt}%
    \textcolor[rgb]{0.173,0.627,0.173}{\rule{1.2em}{1.2ex}}~added material\quad
    \fcolorbox{black}{black!20}{\makebox[1.1em]{\rule{0pt}{0.9ex}}}~missing object\quad
    \textcolor[rgb]{0.839,0.153,0.157}{$\bigstar$}~source\\
    \textcolor[rgb]{0.122,0.467,0.706}{$\bigstar$}~\sysname{} estimate\quad
    \textcolor[rgb]{0.498,0.498,0.498}{\rule[0.5ex]{0.5em}{0.8pt}\raisebox{-0.35ex}{\scalebox{1.5}{\textbullet}}\rule[0.5ex]{0.5em}{0.8pt}}~stops so far\par}
  \caption{Material added by the hypothesis chosen as \sysname{}'s estimate on
    the walk of Figure~\ref{fig:sim-families}e (densities below 0.1 not
    drawn). At stop 1, \sysname{} is on the source (the floor plan alone is
    \SI{4.5}{\meter} off) and its \SI{0.29}{\square\meter} sits beside the
    missing block; by stop 12, 97\,\% of its \SI{1.09}{\square\meter} covers
    the block.}
  \Description{Two copies of the same office floor plan at stops 1 and 12.
    At stop 1 green specks of material lie next to a grey block between the
    corridor and the source; at stop 12 the material covers the block.}
    \vspace{-0.1in}
  \label{fig:splats-walk}
\end{figure}

Over all 197 floors with a complete walk, \sysname{} still finds the
source sooner: it is within \SI{1}{\meter} sooner than the floor plan
alone on 83 floors and later on 19 ($p = 10^{-10}$), and finds the source
on 179 floors against 155.
Its mean error over the walk, \SI{2.31}{\meter} against
\SI{2.45}{\meter}, is not significantly lower ($p = 0.055$), and the
floor plan alone is within \SI{1}{\meter} at slightly more stops (4.7
against 4.3, $p = 0.09$).
The difference comes from the 55 trivial floors, where the plan alone is
already right and the primitives sometimes move the estimate away: the
mean error there is \SI{1.18}{\meter} against \SI{0.58}{\meter}, and 48
of the 55 walks end within \SI{1}{\meter} against all 55 for the floor
plan alone.
On the 67 unreachable floors, \sysname{} comes within \SI{1}{\meter} on
49 floors against 32, with a mean error of \SI{3.15}{\meter} against
\SI{3.57}{\meter} ($p = 5\times10^{-5}$).

The primitives do not rebuild the hidden objects; they add a small amount
of material where it explains the records (Figure~\ref{fig:splats-walk}).
On the reachable floors, the winning hypothesis at the last stop invents
a median of \SI{0.73}{\square\meter}, a median of 46\,\% of it on a
hidden object; over all stops, winners within \SI{1}{\meter} of the
source place 39\,\% of their material on hidden objects and winners
farther away 17\,\%.
A stop takes a median of \SI{15}{\minute} of wall-clock time
(interquartile range 12--\SI{17}{\minute}) on one RTX~4090 GPU with the
three fits in parallel: about \SI{1.3}{\minute} for the localization map
and bookkeeping, the rest for the fits, typically one new hypothesis of
600 iterations and two kept ones of 200, each iteration one simulation
and its gradient.
A 12-stop walk takes a median of \SI{2.9}{\hour}.

\begin{figure*}[t]
  \centering
  \newlength{\realmapw}\setlength{\realmapw}{0.2\textwidth}%
  \newcommand*\vbar[3]{$\vcenter{\hbox{\scriptsize\begin{tabular}{@{}c@{}}#2\\[1pt]
    \rotatebox{90}{\includegraphics[trim=#1, clip, width=0.9\realmapw, height=6pt]{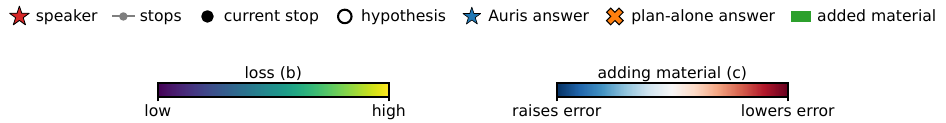}}\\[1pt]
    #3\end{tabular}}}$}%
  \begin{subfigure}[t]{0.2\textwidth}\centering$\vcenter{\hbox{\includegraphics[width=\linewidth]{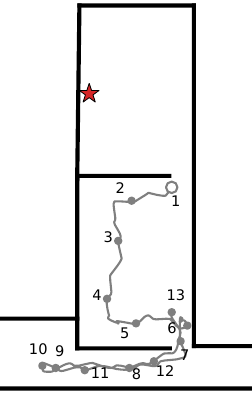}}}$\caption{Path so far}\end{subfigure}\hspace{0.02\textwidth}
  \begin{subfigure}[t]{0.26\textwidth}\centering$\vcenter{\hbox{\includegraphics[width=\realmapw]{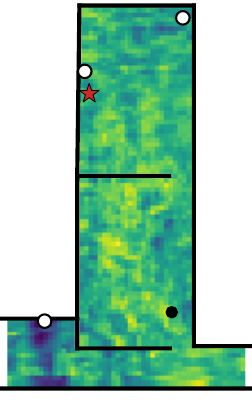}}}$\hspace{2pt}\vbar{75.75 12.3 267.11 39.59}{high}{low}\caption{Loss, floor plan alone}\end{subfigure}\hspace{0.01\textwidth}
  \begin{subfigure}[t]{0.27\textwidth}\centering$\vcenter{\hbox{\includegraphics[width=\realmapw]{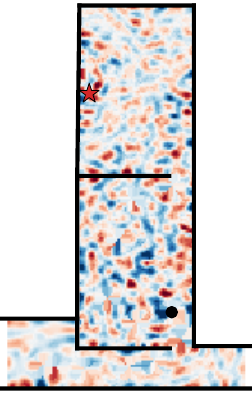}}}$\hspace{2pt}\vbar{267.25 12.3 75.61 39.59}{lowers\\error}{raises\\error}\caption{Error map, start of the fit}\end{subfigure}\hspace{0.02\textwidth}
  \begin{subfigure}[t]{0.2\textwidth}\centering$\vcenter{\hbox{\includegraphics[width=\linewidth]{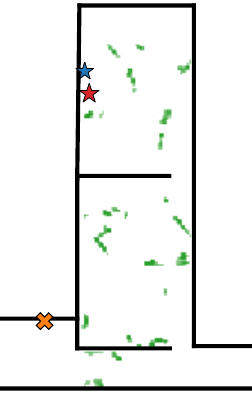}}}$\caption{Added material}\end{subfigure}\\[3pt]
  {\footnotesize
    \textcolor[rgb]{0.839,0.153,0.157}{$\bigstar$}~speaker\quad
    \textcolor[rgb]{0.498,0.498,0.498}{\rule[0.5ex]{0.5em}{0.8pt}\raisebox{-0.35ex}{\scalebox{1.5}{\textbullet}}\rule[0.5ex]{0.5em}{0.8pt}}~stops\quad
    \raisebox{-0.35ex}{\scalebox{1.8}{\textbullet}}~current stop\quad
    \raisebox{-0.25ex}{\scalebox{1.6}{$\circ$}}~hypothesis\quad
    \textcolor[rgb]{0.122,0.467,0.706}{$\bigstar$}~\sysname{} estimate\quad
    \textcolor[rgb]{1,0.498,0.055}{\scalebox{1.3}{$\boldsymbol{\times}$}}~floor plan alone\quad
    \textcolor[rgb]{0.173,0.627,0.173}{\rule{1.2em}{1.2ex}}~added material\par}
  \caption{Walk~2 on real recordings, at stop 13. (a)~Path so far and the
    speaker. (b)~Loss of the floor plan alone, with the three hypotheses; its
    lowest point lies in the corridor, \SI{10.4}{\meter} from the speaker.
    (c)~Where adding material lowers (red) or raises (blue) the loss of the
    chosen hypothesis. (d)~The material it adds. Fitting lowers the loss to
    0.72 at \SI{1.0}{\meter} from the speaker, 0.76 at \SI{5.4}{\meter} and
    only 0.86 at the answer of the floor plan alone, so \sysname{} answers
    \SI{1.0}{\meter} from the speaker.}
  \Description{Four tall floor plans of a corridor and two rooms. The first
    shows a walk of 13 numbered stops from one room into the corridor and a
    red star for the speaker in the other room. The second is a heat map of
    the loss with three white circles, one next to the speaker and one in
    the corridor at the darkest spot. The third is a red and blue map of
    where adding material lowers or raises the loss. The fourth shows
    scattered green material, a blue star next to the speaker and an orange
    cross in the corridor.}
    \vspace{-0.15in}
  \label{fig:real-best}
\end{figure*}

\subsection{Real-world results}
\label{sec:eval-results-real}

Table~\ref{tab:real} gives the mean error over the stops of each real
walk, and Figure~\ref{fig:real-best} shows Walk~2 at one stop.
Averaged over its two runs, \sysname{} has the lowest mean error of the
four systems on Walks~1 and~2 and is level with the floor plan alone on
Walk~3.
On Walk~2, through the other room and the corridor 5--\SI{12}{\meter} from
speaker A, \sysname{} and the floor plan alone answer at the same cells for
most of the first nine stops; from stop 10 on, in the corridor, the floor
plan alone answers 10.4--\SI{11.3}{\meter} from the speaker, while
\sysname{} answers \SI{1.0}{\meter} from it at all six remaining stops in
one run and at four of them in the other, and both runs end
\SI{1.0}{\meter} from the speaker.
On Walk~1, in the room opposite speaker A, \sysname{} averages 2.45 and
\SI{2.18}{\meter} against \SI{4.11}{\meter} for the floor plan alone, and
ends 3.2 and \SI{1.8}{\meter} from the speaker against \SI{5.7}{\meter}.
On Walk~3, from \SI{13.7}{\meter} to \SI{1.6}{\meter} from speaker B inside
the cabinet, \sysname{} first comes within \SI{1}{\meter} at stops 6 and 9
in its two runs, against stop 10 for the floor plan alone, while its mean
error, 2.17 and \SI{2.51}{\meter}, stays close to that of the floor plan
alone (\SI{2.40}{\meter}).
SRP-PHAT and I-ASM, given the same records, average
4.32--\SI{7.74}{\meter} and are never within \SI{1}{\meter} on any of the
three walks.

\begin{table}[t]
  \centering
  \caption{Real recordings: mean error (m) over the stops of each walk.
    \sysname{} was run twice (different random starts of the primitives),
    with the settings of the simulation. Bold: lowest error (for \sysname{},
    the mean of its two runs).}
  \label{tab:real}
  \footnotesize
  \setlength{\tabcolsep}{4pt}
  \begin{tabular}{@{}l c c ccc@{}}
    \toprule
    Walk & Stops & \sysname{} & Plan alone & SRP-PHAT & I-ASM \\
    \midrule
    Walk 1 & 14 & \textbf{2.45, 2.18} & 4.11 & 4.97 & 4.85 \\
    Walk 2 & 15 & \textbf{3.85, 3.11} & 7.07 & 5.95 & 5.47 \\
    Walk 3 & 14 & \textbf{2.17, 2.51} & 2.40 & 7.74 & 4.32 \\
    \bottomrule
  \end{tabular}
\end{table}

\begin{table}[t]
  \centering
  \caption{Ablations on the reachable floors whose walk with the variant
    reached stop 12. Each cell: variant / final configuration. Mean error
    over the 12 stops ($p$: Wilcoxon, paired by floor). Within
    \SI{1}{\meter}: Floors reached, median First stop, and floors on which
    the variant is Sooner / later. Material: median area added by the chosen
    hypothesis at stop 12.}
  \label{tab:ablation}
  \footnotesize
  \setlength{\tabcolsep}{2.5pt}
  \begin{tabular}{@{}l c cc ccc c@{}}
    \toprule
     & & & & \multicolumn{3}{c}{Within \SI{1}{\meter} of the source} & \\
    \cmidrule(lr){5-7}
     & Compared
     & \begin{tabular}[b]{@{}c@{}}Mean\\error (m)\end{tabular}
     & $p$
     & Floors
     & \begin{tabular}[b]{@{}c@{}}First\\stop\end{tabular}
     & \begin{tabular}[b]{@{}c@{}}Sooner /\\later\end{tabular}
     & \begin{tabular}[b]{@{}c@{}}Material\\(\si{\square\meter})\end{tabular} \\
    \midrule
    No price         & 11 & 2.45 / 2.23 & 0.12 & 11 / 11 & 8 / 5   & 2 / 3 & 9.72 / 0.67 \\
    Full band        & 12 & 1.88 / 2.34 & 0.11 & 11 / 12 & 1 / 4.5 & 4 / 3 & 0.43 / 0.73 \\
    No densification & 11 & 1.89 / 2.37 & 0.08 & 11 / 11 & 2 / 4   & 4 / 1 & 0.81 / 0.71 \\
    \bottomrule
  \end{tabular}
  \vspace{-0.1in}
\end{table}

\subsection{Ablations}
\label{sec:eval-ablation}
We remove one part of the method at a time on 16 reachable floors, three
or four per family, keeping the walks, records and random start of the
final configuration.
\emph{No price} sets $\lambda = 0$ in the fit and in the ranking;
\emph{full band} fits the whole band from the first iteration instead of
widening it from \SI{350}{\hertz}, for new and kept hypotheses;
\emph{no densification} never clones, splits, prunes or relocates
primitives and never resets their opacities, so a fit can only move,
reshape and fade its initial primitives.
Table~\ref{tab:ablation} compares each variant with the final configuration
over the 12 stops, on the 11 or 12 of these floors whose walk with the
variant had reached stop 12.
Without the price, the fits invent 15 times more material (a median of
\SI{9.7}{\square\meter} against \SI{0.67}{\square\meter} at stop 12) and put
less of it on the hidden objects (17\,\% against 32\,\% for the hypothesis
chosen as \sysname{}'s estimate at stop 12), while the differences in
localization are not significant.
Fitting the full band from the first iteration, or fitting without
densification, relocation and opacity resets, gives earlier median first
stops (1 against 4.5 and 2 against 4), but paired by floor neither is
significantly sooner (sooner than the final configuration on 4 floors and
later on 3, and sooner on 4 and later on 1; sign test $p = 1.0$ and $0.38$),
and the mean error, lower for both variants, is not significantly so (1.88
against \SI{2.34}{\meter}, $p = 0.11$, and 1.89 against \SI{2.37}{\meter},
$p = 0.08$).
We keep the band schedule and the adaptive control because they are part of
the Gaussian-splatting recipe that the fits follow, but on these floors
neither is needed for localization, and a larger study may show that the
simpler fits suffice.
Removing the primitives altogether leaves the floor plan alone
(Table~\ref{tab:sim}).
A single-hypothesis variant is not reported: since the best cell of the
localization map is always a hypothesis or within \SI{1}{\meter} of one,
it would stay within \SI{1}{\meter} of the answer of the floor plan alone.
The two rules that distinguish the final configuration from our earlier
one, keeping the best cell of the localization map among the hypotheses
and fitting from the first stop rather than the third, do not
significantly change the first stop within \SI{1}{\meter} (median 6 for
both; sooner on 19 floors, later on 20) or the mean error over the stops
both walked (\SI{2.73}{\meter} for the earlier configuration and
\SI{2.77}{\meter} for the final one, $p = 0.79$) on the 71 floors walked
with both.

\section{\editharsh{Future Directions}}
\label{sec:discussion}
\editharsh{Real-world experiments show promising source
localization capabilities of \sysname{}. Three extensions can further broaden \sysname{}'s efficacy.
Its loss shares one gain per frequency across stops, so the system
requires information about the source signal.
A source prior, such as a speech model, would let this gain vary and
extend \sysname{} to more diverse scenarios.
Its primitives only add material, so a building that has changed a lot
needs more than a small correction.
A second sensor, such as the cameras on the glasses or a radar that
sees through smoke, could first update the plan at locations that have
larger deviations compared to the floor plan to aid the system.
Finally, the loss assumes one source, and our evaluation adds noise but
not the ambient sound of a real building.
Since reciprocity predicts every candidate at once, several sources
could be scored jointly, and ambient sound modeled as a diffuse field.}

\section{\editharsh{Conclusion}}
\label{sec:conclusion}
We presented \sysname{}, which localizes indoor sound sources using wearable microphone array (smartglasses) and a floor plan as its only map. By simulating sound propagation at inference time, it identifies source locations with minimal additional geometry.
On the 75 of 200 simulated floors where the plan alone often errs but its
localization map holds the source among its three lowest minima,
\sysname{} comes within \SI{1}{\meter} of the source on every floor.
On real recordings from smart glasses, with the same settings, its mean
error over two runs is lower than that of the floor plan alone on two
walks (2.32 and \SI{3.48}{\meter} against 4.11 and \SI{7.07}{\meter}) and
level on a third (2.34 against \SI{2.40}{\meter}), and on a walk through
another room and a corridor it ends \SI{1.0}{\meter} from the sound source,
where the floor plan alone ends \SI{10.4}{\meter} away.

\bibliographystyle{ACM-Reference-Format}
\bibliography{references}

\appendix
\section*{Appendix}
\section{Settings}
\label{app:params}

\begin{center}
  \captionof{table}{Settings of every walk, simulated and real.}
  \label{tab:params}
  \small
  \begin{tabular}{@{}>{\raggedright\arraybackslash}p{0.34\columnwidth}
                     >{\raggedright\arraybackslash}p{0.60\columnwidth}@{}}
    \toprule
    Setting & Value \\
    \midrule
    Grid / candidate spacing & \SI{10}{\centi\meter} / \SI{20}{\centi\meter} \\
    Analysis band & \SIrange{150}{1400}{\hertz} \\
    Wall material & $c_w = 3c_0$, $\rho_w = 20\rho_0$ ($R^2 \approx \SI{93.6}{\percent}$ per interface) \\
    Volumetric damping & \SI{18.5}{\per\second}, in the model and in the synthesized records \\
    Record window $T$ & $\max(80, 80\,L/\SI{12}{\meter})$\,\si{\milli\second}: 100 / \SI{133}{\milli\second} on the $15\times10$ / $20\times14$\,\si{\meter} floors \\
    Record alignment & emission times known up to one offset per walk; residual $\pm\SI{5}{\milli\second}$ \\
    Hypotheses $N_h$ / kept / grace margin $\delta$ & 3 / 2 / 0.10 \\
    Hypothesis separation / retry & \SI{1}{\meter} / 3 stops \\
    Best cell of the localization map & always a hypothesis or within \SI{1}{\meter} of one \\
    First geometry fit & stop 1 \\
    Material price $\lambda$ & 0.1 per \si{\square\meter}, in the fit and in the ranking \\
    Primitives at start / cap & 450 / 1536 ($15\times10$\,\si{\meter}), 840 / 3072 ($20\times14$\,\si{\meter}) \\
    Fit, new / kept hypothesis & 600 / 200 Adam iterations; learning rates: positions $8\times10^{-4} \rightarrow 8\times10^{-6}$ times $0.6\,L$, scales 0.025, rotations 0.005, opacities 0.125 \\
    Band (upper edge) & 350 $\rightarrow$ 700 $\rightarrow$ \SI{1400}{\hertz} from iteration 0 / 350 / 450 (new) or 0 / 100 / 140 (kept); lower edge \SI{150}{\hertz} \\
    Densify (clone, split, prune) & every 4 iterations, 20--344 (new) or 4--96 (kept); threshold: top 5\,\% of mean positional gradients at the first densification \\
    Relocation and opacity reset & iterations 100, 200, 300 (new) and 50 (kept) \\
    Random start & one per floor \\
    \bottomrule
  \end{tabular}
\end{center}

\end{document}